\documentclass[letterpaper]{article}
\usepackage[preprint]{aaai2027}
\usepackage[hyphens]{url}
\usepackage{graphicx}
\usepackage{natbib}
\usepackage{caption}
\usepackage{booktabs}
\title{Residual-Guided Model Selection for Terminal-Based Coding Agents}

\author{
    Chang Zhou\textsuperscript{1},
    Zhaoling Chen\textsuperscript{2},
    Qian Zhang\textsuperscript{2}\thanks{Corresponding author: qzhang@cs.ucr.edu.}
}

\affiliations{
    \textsuperscript{1}University of Wisconsin--Madison\\
    \textsuperscript{2}University of California, Riverside\\
    czhou298@wisc.edu,
    zhaoling.chen@email.ucr.edu,
    qzhang@cs.ucr.edu
}

\usepackage{color}

\usepackage{tikz}
\usetikzlibrary{arrows.meta}
\begin{document}
\maketitle

\begin{abstract}
A terminal observation does not by itself indicate whether a command
produced the outcome an agent expected. We introduce ARFA, which
records expectations before command execution and uses a weighted
execution residual to select the model for the next reasoning turn.
We compare six routing policies for each of two model pairs on
100 InterCode NL2Bash tasks reserved for routing evaluation.
Relative to always using the slow model, ARFA reduced mean
wall-clock time per attempt by 21.5\% with Gemma and 14.4\% with
Qwen, solving 37 versus 28 tasks and 42 versus 41, respectively.
The Gemma configuration also solved 37 tasks versus 26 for an
expectation-completeness gate. Compared with learned observation-only
routing, Gemma solved more tasks but took longer, while Qwen solved
one additional task at nearly the same mean time. Further model-pair
experiments show that fewer slow-model calls need not reduce mean
task time. In a separate development ablation with one cross-family
pair, structured handoff used less time and fewer tokens than
bounded visible history, with 28 versus 29 tasks solved.
\end{abstract}

\begin{figure*}[t]
\centering
% ---- ARFA palette: blue = expectation, orange = observation, gray = neutral ----
\definecolor{arfaExpBg}{HTML}{EEF4FC}\definecolor{arfaExpLine}{HTML}{9DBCE6}
\definecolor{arfaExpAcc}{HTML}{3D7BD9}\definecolor{arfaExpText}{HTML}{1F4E99}
\definecolor{arfaObsBg}{HTML}{FFF4E6}\definecolor{arfaObsLine}{HTML}{F2BF85}
\definecolor{arfaObsAcc}{HTML}{E07B1F}\definecolor{arfaObsText}{HTML}{A85513}
\definecolor{arfaGrayBg}{HTML}{F5F6F8}\definecolor{arfaGrayLine}{HTML}{9AA3B2}
\definecolor{arfaInk}{HTML}{1F2937}\definecolor{arfaMute}{HTML}{6B7280}
\definecolor{arfaOk}{HTML}{2E9C84}\definecolor{arfaBad}{HTML}{D64545}
\begin{tikzpicture}[
 x=1pt,y=-1pt,
 arfa box/.style={draw=arfaGrayLine,line width=.55pt,rounded corners=3pt,fill=white},
 arfa flow/.style={draw=arfaInk!85,line width=.65pt,
   -{Stealth[length=3.8pt,width=3pt]},rounded corners=2.5pt},
 arfa recorded/.style={arfa flow,draw=arfaExpAcc,dash pattern=on 2.4pt off 1.8pt},
 arfa observed/.style={arfa flow,draw=arfaObsAcc},
 arfa text/.style={font=\sffamily\fontsize{9.2}{11}\selectfont,
   inner sep=0pt,outer sep=0pt,text=arfaInk},
 arfa small/.style={arfa text,font=\sffamily\fontsize{8.3}{10}\selectfont},
 arfa label/.style={arfa text,font=\sffamily\fontsize{7.2}{9}\selectfont,text=arfaMute},
 arfa code/.style={arfa text,font=\ttfamily\frenchspacing\fontsize{7.8}{9}\selectfont},
 arfa math/.style={arfa text,font=\sffamily\footnotesize},
 arfa title/.style={arfa text,font=\sffamily\bfseries\fontsize{9.2}{11}\selectfont},
 arfa section/.style={arfa text,font=\sffamily\bfseries\fontsize{10}{12}\selectfont},
 arfa tag/.style={arfa text,font=\sffamily\fontsize{7}{8}\selectfont,
   rounded corners=3.5pt,inner xsep=3pt,inner ysep=1.6pt,
   fill=white,draw=arfaGrayLine,line width=.4pt,text=arfaInk!80},
 arfa chip/.style={arfa text,font=\sffamily\fontsize{7.2}{8}\selectfont,
   rounded corners=2.5pt,minimum width=26pt,minimum height=11pt,
   line width=.5pt,draw=arfaGrayLine,fill=white},
 arfa icon/.style={draw=arfaInk,line width=.55pt,line join=round},
 pics/arfa ok/.style={code={
   \fill[arfaOk!15] (0,0) circle (3.6pt); \draw[arfaOk,line width=.5pt] (0,0) circle (3.6pt);
   \draw[arfaOk,line width=.8pt,line cap=round,line join=round] (-1.7,0.1)--(-0.5,1.4)--(1.8,-1.4);
 }},
 pics/arfa bad/.style={code={
   \fill[arfaBad!15] (0,0) circle (3.6pt); \draw[arfaBad,line width=.5pt] (0,0) circle (3.6pt);
   \draw[arfaBad,line width=.8pt,line cap=round] (-1.4,-1.4)--(1.4,1.4) (-1.4,1.4)--(1.4,-1.4);
 }},
 pics/arfa processor/.style={code={
   \draw[arfa icon] (0,0) rectangle (8,7); \draw[arfa icon] (2,2) rectangle (6,5);
   \foreach \x in {2,6}{\draw[arfa icon] (\x,-1.5)--(\x,0); \draw[arfa icon] (\x,7)--(\x,8.5);}
   \foreach \y in {2,5}{\draw[arfa icon] (-1.5,\y)--(0,\y); \draw[arfa icon] (8,\y)--(9.5,\y);}
 }},
 pics/arfa document/.style={code={
   \draw[arfa icon,fill=white] (0,0)--(5,0)--(8,3)--(8,10)--(0,10)--cycle;
   \draw[arfa icon] (5,0)--(5,3)--(8,3); \draw[arfa icon] (2,5)--(6,5); \draw[arfa icon] (2,7.5)--(6,7.5);
 }}
]
\useasboundingbox (0,-2) rectangle (504,264);

% ======================= Panel headers =======================
\node[arfa section,anchor=base west] at (12,10)  {(a) Generate and execute};
\node[arfa section,anchor=base west] at (171,10) {(b) Compute residual};
\node[arfa section,anchor=base west] at (350,10) {(c) Select next model};
\foreach \a/\b in {12/152,171/329,350/498}
  \draw[arfaGrayLine,line width=.5pt] (\a,17)--(\b,17);

% ======================= (a) Generate and execute =======================
\draw[arfa box,fill=arfaGrayBg] (12,23) rectangle (152,45);
\pic at (21,29.5) {arfa processor};
\node[arfa title,anchor=base west] at (38,37.5) {Current model};
\node[arfa tag,anchor=base east] at (146,37.5) {initially slow};

\begin{scope}
  \clip[rounded corners=3pt] (12,55) rectangle (152,137);
  \fill[white] (12,55) rectangle (152,137);
  \fill[arfaExpBg] (12,55) rectangle (152,71);
\end{scope}
\draw[arfaExpLine,line width=.7pt,rounded corners=3pt] (12,55) rectangle (152,137);
\draw[arfaExpLine,line width=.4pt] (12,71)--(152,71);
\begin{scope}[arfa icon/.append style={draw=arfaExpText}]\pic at (21,58) {arfa document};\end{scope}
\node[arfa title,anchor=base west,text=arfaExpText] at (36,66.5) {Pre-execution record};
\node[arfa label,anchor=base west] at (20,83)  {cmd};
\node[arfa code, anchor=base west] at (52,83)  {find . -name \textquotesingle*.log\textquotesingle};
\node[arfa label,anchor=base west] at (20,95)  {plan};
\node[arfa small,anchor=base west] at (52,95)  {list, then count};
\node[arfa label,anchor=base west] at (20,107) {expect};
\node[arfa small,anchor=base west,text=arfaExpText] at (52,107) {``List matching files.''};
\node[arfa label,anchor=base west] at (20,119) {streams};
\node[arfa small,anchor=base west,text=arfaExpText] at (52,119) {exit 0 $\cdot$ out $\neq\emptyset$ $\cdot$ err $\emptyset$};
\node[arfa label,anchor=base west] at (20,131) {next};
\node[arfa code, anchor=base west] at (52,131) {xargs wc -l};

\begin{scope}
  \clip[rounded corners=3pt] (12,149) rectangle (152,205);
  \fill[white] (12,149) rectangle (152,205);
  \fill[arfaObsBg] (12,149) rectangle (152,165);
\end{scope}
\draw[arfaObsLine,line width=.7pt,rounded corners=3pt] (12,149) rectangle (152,205);
\draw[arfaObsLine,line width=.4pt] (12,165)--(152,165);
\foreach \x/\c in {20/arfaBad!60,26.5/arfaObsAcc!70,33/arfaOk!60} \fill[\c] (\x,157) circle (1.9pt);
\node[arfa title,anchor=base west,text=arfaObsText] at (41,160.5) {Terminal observation};
\node[arfa code,anchor=base west] at (20,176.5) {\$ find . -name \textquotesingle*.log\textquotesingle};
\node[arfa label,anchor=base west,font=\sffamily\itshape\fontsize{7.5}{9}\selectfont] at (20,187) {(no output)};
\draw[arfaObsLine!70,line width=.35pt] (20,191)--(144,191);
\node[arfa small,anchor=base west,text=arfaObsText] at (20,200.5) {exit 0 $\cdot$ out $\emptyset$ $\cdot$ err $\emptyset$};

\draw[arfa flow] (82,45)--(82,55) node[arfa label,midway,right=5pt] {propose};
\draw[arfa flow] (82,137)--(82,149) node[arfa label,midway,right=5pt] {execute};

% ======================= (b) Compute residual =======================
\draw[arfa box] (171,23) rectangle (329,81);
\begin{scope}\clip[rounded corners=3pt] (171,23) rectangle (329,81);
  \fill[arfaGrayBg] (171,23) rectangle (329,38);\end{scope}
\draw[arfaGrayLine,line width=.55pt,rounded corners=3pt] (171,23) rectangle (329,81);
\draw[arfaGrayLine!60,line width=.35pt] (171,38)--(329,38);
\draw[arfaObsAcc,line width=.6pt,rounded corners=3pt,fill=arfaObsBg] (253,40.5) rectangle (297,79);
\node[arfa title,anchor=base west] at (179,34) {Streams};
\foreach \x/\t in {236/Exit,275/Stdout,313/Stderr} \node[arfa small,anchor=base] at (\x,34) {\t};
\fill[arfaExpAcc] (181,47) circle (1.8pt);
\node[arfa small,anchor=base west,text=arfaExpText] at (186,50) {Expected};
\node[arfa small,anchor=base] at (236,50) {0};
\node[arfa small,anchor=base] at (275,50) {nonempty};
\node[arfa small,anchor=base] at (313,50) {empty};
\fill[arfaObsAcc] (181,60) circle (1.8pt);
\node[arfa small,anchor=base west,text=arfaObsText] at (186,63) {Observed};
\node[arfa small,anchor=base] at (236,63) {0};
\node[arfa small,anchor=base,font=\sffamily\bfseries\fontsize{8.3}{10}\selectfont,text=arfaObsText] at (275,63) {empty};
\node[arfa small,anchor=base] at (313,63) {empty};
\node[arfa label,anchor=base west] at (186,76) {Match};
\pic at (236,73) {arfa ok}; \pic at (275,73) {arfa bad}; \pic at (313,73) {arfa ok};

\draw[arfa recorded] (152,116)--(160,116)--(160,47)--(171,47);
\draw[arfa observed] (152,197)--(165,197)--(165,60)--(171,60);

\draw[arfa box] (171,89) rectangle (329,165);
\begin{scope}\clip[rounded corners=3pt] (171,89) rectangle (329,165);
  \fill[arfaGrayBg] (171,89) rectangle (329,104);\end{scope}
\draw[arfaGrayLine,line width=.55pt,rounded corners=3pt] (171,89) rectangle (329,165);
\draw[arfaGrayLine!60,line width=.35pt] (171,104)--(329,104);
\node[arfa title,anchor=base west] at (179,100) {Weighted checks};
\node[arfa math,anchor=base east] at (321,100) {$w_i$};
\foreach \y/\lab/\w/\m in {116/Exit status/0.45/0, 127/Stdout/0.20/1, 138/Stderr/0.20/0,
                            149/Error text/0.15/0, 160/Missing output/0.20/1}{
  \node[arfa small,anchor=base west] at (179,\y) {\lab};
  \ifnum\m=1
    \fill[arfaObsAcc] (240,{\y-6.3}) rectangle ({240+\w*130},{\y-0.9});
    \node[arfa math,anchor=base east,text=arfaObsText,font=\sffamily\bfseries\footnotesize] at (321,\y) {\w};
  \else
    \draw[arfaGrayLine,fill=arfaGrayBg,line width=.4pt] (240,{\y-6.3}) rectangle ({240+\w*130},{\y-0.9});
    \node[arfa math,anchor=base east,text=arfaMute] at (321,\y) {\w};
  \fi
}

\draw[arfa box,draw=arfaInk!80,line width=.9pt] (171,173) rectangle (329,208);
\node[arfa text,font=\fontsize{9.5}{11}\selectfont] at (250,190.5)
  {$r_t=\displaystyle\frac{\sum_{i\in I_t}w_i m_{ti}}{\sum_{i\in I_t}w_i}
    =\frac{\textcolor{arfaObsText}{0.40}}{1.20}\approx\textcolor{arfaObsText}{\mathbf{0.33}}$};

\draw[arfa flow] (250,81)--(250,89);
\draw[arfa flow] (250,165)--(250,173);

% ======================= (c) Select next model =======================
\draw[arfa box] (350,23) rectangle (498,124.5);
\begin{scope}\clip[rounded corners=3pt] (350,23) rectangle (498,124.5);
  \fill[arfaGrayBg] (350,23) rectangle (498,38);
  \fill[arfaBad!7] (350,96.5) rectangle (498,109.5);\end{scope}
\draw[arfaGrayLine,line width=.55pt,rounded corners=3pt] (350,23) rectangle (498,124.5);
\draw[arfaGrayLine!60,line width=.35pt] (350,38)--(498,38);
\node[arfa title,anchor=base west] at (358,34) {Fast-call eligibility};
\node[arfa small,anchor=base west] at (358,50) {No parse warning};      \pic at (488,47) {arfa ok};
\node[arfa small,anchor=base west] at (358,62) {Exit status available}; \pic at (488,59) {arfa ok};
\node[arfa small,anchor=base west] at (358,74) {Residual available};    \pic at (488,71) {arfa ok};
\draw[arfaGrayLine!60,line width=.35pt] (358,80)--(490,80);
\node[arfa small,anchor=base west] at (358,92) {Completeness};
\node[arfa math,anchor=base east] at (479,92) {$q_t{=}0.78\geq0.70$}; \pic at (488,89) {arfa ok};
\node[arfa small,anchor=base west,font=\sffamily\bfseries\fontsize{8.3}{10}\selectfont] at (358,106) {Mismatch};
\node[arfa math,anchor=base east] at (479,106) {$r_t{=}0.33\not<\tau$}; \pic at (488,103) {arfa bad};
\node[arfa small,anchor=base west] at (358,118) {Fast-call streak};
\node[arfa math,anchor=base east] at (479,118) {$n_t{=}0<K$}; \pic at (488,115) {arfa ok};

\draw[arfa flow] (329,190.5)--(339,190.5)--(339,103)--(350,103);
\node[arfa math,anchor=base west] at (342,183) {$r_t$};

\draw[arfaGrayLine,line width=.6pt,fill=arfaGrayBg,line join=round]
  (424,131)--(451,143)--(424,155)--(397,143)--cycle;
\node[arfa small] at (424,143) {All pass?};
\draw[arfa flow] (424,124.5)--(424,131);

\draw[arfa box,draw=arfaGrayLine!80] (350,167) rectangle (419,189);
\node[arfa title,anchor=base,text=arfaInk!60] at (384.5,181.5) {Fast model};
\draw[arfa box,fill=arfaGrayBg,draw=arfaInk!85,line width=.9pt] (429,167) rectangle (498,189);
\node[arfa title,anchor=base] at (463.5,181.5) {Slow model};
\draw[arfa flow,draw=arfaGrayLine,dash pattern=on 2pt off 1.6pt] (397,143)--(384.5,143)--(384.5,167);
\draw[arfa flow,line width=.9pt] (451,143)--(463.5,143)--(463.5,167);
\node[arfa label,anchor=east] at (381,157) {yes};
\node[arfa label,anchor=west,text=arfaInk] at (467,157) {no};

% ======================= Loop back =======================
\draw[arfaInk!55,line width=.6pt,rounded corners=3pt]
  (463.5,189)--(463.5,216)--(4,216)--(4,34);
\draw[arfaInk!55,line width=.6pt] (384.5,189)--(384.5,216);
\fill[arfaInk!65] (384.5,216) circle (1.1pt);
\draw[arfa flow,draw=arfaInk!55] (4,34)--(12,34);
\node[arfa small,fill=white,inner xsep=4pt,inner ysep=1.5pt,text=arfaInk!80] at (250,216)
  {Next turn: selected model + visible context (d)};

% ======================= (d) Visible context (single strip) =======================
\path[fill=arfaGrayBg] (12,226) rectangle (498,262);
\draw[arfaGrayLine,line width=.5pt] (12,226)--(498,226);
\draw[arfaGrayLine,line width=.4pt] (12,262)--(498,262);
\node[arfa section,anchor=base west] at (18,241) {(d) Visible context};
\node[arfa section,anchor=base west] at (18,254) {at a model switch};
\foreach \x in {122,248,372} \draw[arfaGrayLine!60,line width=.35pt] (\x,231)--(\x,257);

\node[arfa title,anchor=base east] at (202,240) {Bounded history};
\node[arfa tag,anchor=base west] at (206,240) {default};
\node[arfa title,anchor=base east] at (326.5,240) {Structured state};
\node[arfa tag,anchor=base west] at (330.5,240) {ablation};
\node[arfa title,anchor=base east] at (453,240) {Observation only};
\node[arfa tag,anchor=base west] at (457,240) {ablation};

\node[arfa chip,fill=arfaGrayBg,draw=arfaInk!60] at (141,252.5) {Task};
\foreach \x in {170,199,228} \node[arfa chip] at (\x,252.5) {msg};
\node[arfa chip,fill=arfaGrayBg,draw=arfaInk!60] at (281.5,252.5) {Task};
\node[arfa chip,fill=arfaObsBg,draw=arfaObsLine,text=arfaObsText] at (310.5,252.5) {Obs.};
\node[arfa chip,fill=arfaExpBg,draw=arfaExpLine,text=arfaExpText] at (339.5,252.5) {Record};
\node[arfa chip,fill=arfaGrayBg,draw=arfaInk!60] at (422.5,252.5) {Task};
\node[arfa chip,fill=arfaObsBg,draw=arfaObsLine,text=arfaObsText] at (451.5,252.5) {Obs.};
\end{tikzpicture}
\caption{ARFA's nonterminal execution loop on a running example.
Blue marks recorded expectations; orange marks terminal observations.
(a) Before execution, the current model records the command, plan, expected outcome,
expected exit/stdout/stderr classes, and a candidate continuation; the continuation is
context, not an automatically executed action.
(b) The command exits with status 0 but prints nothing, so the stdout and missing-output
checks fire and $r_t=0.40/1.20\approx0.33$.
(c) All eligibility checks must pass to select the fast model; with $\tau=0.30$
(the Gemma threshold), the mismatch check fails and the slow model takes the next turn.
Here $q_t$ measures expectation completeness and $n_t$ counts consecutive fast calls.
(d) Bounded history is the default; the other handoff modes are development ablations
applied only at model switches. All modes transfer visible information only.}
\label{fig:routing-loop}
\end{figure*}
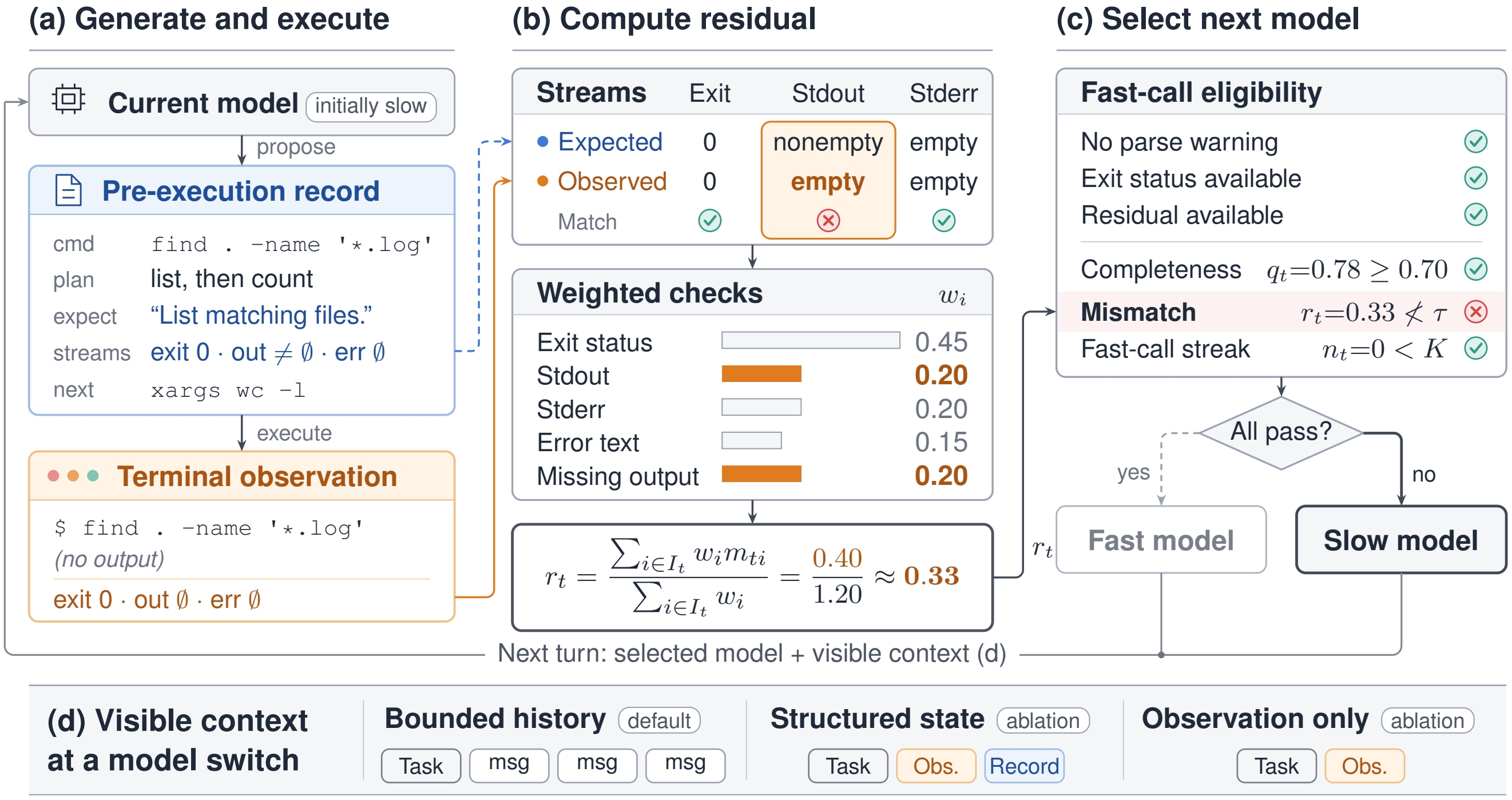

\section{Introduction}
\label{sec:intro}

Language-model agents perform coding tasks through repeated cycles of
reasoning, tool use, and execution feedback
\citep{yao2023react,yang2024sweagent}. The reasoning required can vary
across turns: an agent may continue a planned sequence of commands,
interpret an unexpected result, or revise its approach after a failure.
Using a larger model at every turn can be expensive, while a smaller
model may reduce per-call cost yet require additional steps or fail
to recover. Step-level model selection therefore requires assessing whether a
model with lower per-call cost can handle the next decision without
creating more work later in the task.

Existing approaches route incoming requests using learned preferences
\citep{ong2025routellm} or switch between fast action selection and
slower planning using signals such as invalid actions and lack of
reward \citep{lin2023swiftsage}. More recent work conditions routing
on the agent's execution state \citep{liu2026agenticrouting}.
An execution observation, however, does not by itself specify whether
an action behaved as intended. Empty standard output can be expected
after a quiet check or unexpected when the agent anticipated a list
of matches. Recording that expectation before execution provides an
explicit reference for interpreting the result. We investigate whether
comparing expected and observed outcomes helps select the model for
the next reasoning turn.

We introduce \emph{ARFA}, a routing policy based on an
\emph{execution residual}. When proposing a command, the current model
records checkable expectations about its outcome. After execution,
the controller scores discrepancies between those expectations and
the terminal observation, without an additional model call. The
routing hypothesis is that an outcome consistent with the expectation
may allow the agent to continue its existing plan, whereas a deviation
may require recovery or replanning. ARFA selects the fast model when
the residual is low and the routing guards are satisfied; otherwise,
it selects the slow model. The selected model receives the actual
observation and determines the next action.

Our evaluation examines the signal, the model pair, and the context
passed at a switch. We first assess the association between residuals
and reviewed reasoning-demand labels on trajectories collected
without residual routing. We then compare six policies for each of
two model pairs on the same 100 reserved InterCode NL2Bash tasks
\citep{yang2023intercode}. The controls include fixed-model policies,
learned observation-only routing, an expectation-completeness gate,
and random routing with an approximately matched fast-call share.
Development runs with four within-family pairs and reserved
evaluations with two cross-family pairs examine how model selection
affects task success and full-trajectory cost. A separate development
ablation compares three ways of passing visible state when one model
takes over from another.

On the reserved tasks, ARFA reduces mean wall-clock time relative to
always using the slow model by 14.4\% for Qwen and 21.5\% for Gemma.
It solves 42 rather than 41 tasks with Qwen, and 37 rather than 28
with Gemma. Comparisons with learned observation-only routing reveal
different trade-offs: Gemma solves more tasks at a higher time cost,
while Qwen solves one additional task at nearly the same mean time.
Execution residuals provide a useful routing signal, with benefits
that depend on the model pair and comparator.

Routing fewer calls to the slow model does not ensure a cheaper task.
In the Llama and Phi development runs, slow-model calls fell
while mean task time rose. Handoff also affects total
work: in the Qwen 7B/Gemma 12B development ablation, structured
state used less time and fewer tokens than bounded visible history,
with 28 versus 29 tasks solved. Passing only the task and latest
observation required more model calls than either alternative.
These findings motivate evaluating the routing signal, the model
pair, and the state passed at a switch together over complete
task trajectories.
\section{Related Work}
\label{sec:related-work}

\paragraph{Execution feedback in interactive agents.}
ReAct interleaves reasoning and actions, using observations from
the environment to inform subsequent steps \citep{yao2023react}.
SWE-agent shows how interface design can make that feedback more
useful: its editor rejects changes that introduce lint errors and
returns diagnostics to the agent \citep{yang2024sweagent}. InterCode
provides a controlled setting for studying this interaction, with
shell commands as actions and command results as observations
\citep{yang2023intercode}.

\paragraph{Model routing in agent workflows.}
RouteLLM learns to select a model for an incoming request from
preference data \citep{ong2025routellm}. SwiftSage switches between
fast action selection and slower planning during an interaction,
using triggers that include invalid actions and lack of reward
\citep{lin2023swiftsage}. OpenSquilla conditions model selection on
the agent's execution state \citep{liu2026agenticrouting}, while
TwinRouterBench evaluates routing at individual calls using saved
interaction prefixes and live agent runs \citep{yang2026twinrouterbench}.

\paragraph{Expectations as a routing signal.}
Robot execution monitors have compared predicted and observed
outcomes to detect anomalies in planning models
\citep{mendoza2015anomalies}. In our agent, the model call that
proposes a shell command also records an expectation about its
execution. The controller compares that expectation with the
terminal result and uses the discrepancy to select the next model.
We compare this policy with a learned router that uses terminal
observations and a gate that checks how fully the expectation is
specified without checking whether it was met. We also compare
against random routing with an approximately matched share of fast
calls.
\section{Method}
\label{sec:method}

ARFA selects the model for the next reasoning turn from the
discrepancy between expected and observed command outcomes
(Figure~\ref{fig:routing-loop}). Before execution, the current model
records checkable expectations alongside its proposed command.
After execution, a deterministic controller computes the residual
and applies routing checks for expectation completeness, response
parsing, signal availability, and consecutive fast calls. The selected
model then uses the actual observation and visible task context to
decide whether to continue, revise the plan, or finish. Both models
follow the same response schema and execution loop.

\subsection{Agent loop}

On each nonterminal turn, the prompt asks the selected model for
one shell command, its current plan, an expected outcome in natural
language, structured expectations for the exit status and output
streams, and a candidate continuation if the expectation is met.
The continuation can be a command or a marker for completion or
further reasoning. The controller runs the current command and
records its exit status, standard output, and standard error.
The candidate continuation is carried as context; the controller
does not execute it automatically. The next model reads the actual
observation and decides whether to issue another command or finish.

\subsection{Execution residual}
For each command at step $t$, $S_t$ contains the structured fields
with a specified expectation. Exit status is specified as zero
or nonzero; each output stream is specified as empty or nonempty
after stripping whitespace. Unspecified fields are omitted from
$S_t$. Let $I_t$ contain $S_t$ and the two text checks in
Table~\ref{tab:residual-checks}. With $m_{ti}=1$ when check $i$
detects a mismatch and $m_{ti}=0$ otherwise, the residual is
\begin{equation}
 r_t = \frac{\sum_{i\in I_t} w_i m_{ti}}{\sum_{i\in I_t} w_i}.
 \label{eq:execution-residual}
\end{equation}
Both text checks always contribute their weights to the denominator,
even when their indicators are zero. A structured stdout mismatch and
the missing-output text check can both contribute to the numerator.

\begin{table}[t]
  \centering
  \begin{tabular}{@{}lp{0.55\columnwidth}r@{}}
    \toprule
    Check & \raggedright Condition for a mismatch & $w_i$ \\
    \midrule
    Exit status &
    \raggedright Status differs from the expected zero/nonzero class. &
    0.45 \\
    Stdout &
    \raggedright Stream is empty when output was expected, or vice versa. &
    0.20 \\
    Stderr &
    \raggedright Stream is empty when output was expected, or vice versa. &
    0.20 \\
    Error text &
    \raggedright Success is cued and the observation contains an error term. &
    0.15 \\
    Missing output &
    \raggedright Visible output is cued and stdout is empty. &
    0.20 \\
    \bottomrule
  \end{tabular}
  \caption{Checks and weights for the online execution residual.}
  \label{tab:residual-checks}
\end{table}

The text checks use case-insensitive matching. Success cues are
\emph{success}, \emph{without error}, \emph{exit code 0}, and
\emph{complete}. Output cues are \emph{output}, \emph{print},
\emph{display}, \emph{list}, \emph{show}, \emph{return},
\emph{calculate the mean}, and \emph{result}. These are substring
matches in the expected outcome. Error terms are matched with word
boundaries in the observation: \emph{error}, \emph{failed},
\emph{failure}, \emph{exception}, \emph{traceback},
\emph{syntaxerror}, \emph{permission denied}, \emph{command not
found}, and \emph{no such file}. The residual checks consistency
with the stated expectation; a low score does not establish that
the command or the plan is correct.

\subsection{Model selection and context}
We separately score how completely the model specified its
expectation:
\begin{equation}
 q_t = \frac{1}{3}\left(
 \frac{|S_t|}{3} + \min\{L_t/60,1\} + c_t
 \right),
 \label{eq:expectation-quality}
\end{equation}
where $L_t$ is the trimmed expected-outcome length in characters
and $c_t$ is one if the trimmed candidate continuation is nonempty,
zero otherwise. This score measures completeness without testing
whether the expectation or the candidate continuation is valid.

The residual policy starts with the slow model. When a further
turn is needed, it selects the fast model only if parsing raised
no warning, the exit status and residual are available,
$q_t\geq 0.70$, $r_t<\tau$, and the limit on consecutive fast calls
has not been reached. Otherwise it selects the slow model. In the
reserved evaluation, the limit is one and $\tau$ is $0.35$ for Qwen
and $0.30$ for Gemma, with both thresholds fixed before the
reserved evaluation. Residual computation and model selection
require no additional inference call.

The main evaluation retains a bounded window of visible messages
across model switches. In a separate handoff ablation, we replace
that window on switches with either (i) the task, latest observation,
and structured state containing the previous plan, command,
expectations, and candidate continuation or (ii) the task and latest
observation without that state. When the model role stays the same,
both alternatives retain the usual history window. All three modes
pass visible messages or fields only.
\section{Offline Residual Diagnostics}
\label{sec:offline-diagnostics}

\paragraph{Shadow collection.}
We first studied the residual without letting it choose the next
model. Qwen2.5-Coder 7B, Qwen2.5-Coder 14B, and Llama 3.1 8B
each ran the same 100 InterCode NL2Bash tasks, yielding
300 trajectories and 790 executed commands. Models stated their
expectations before execution and remained fixed throughout each
trajectory. We split the 100 tasks by task ID into development,
validation, and test sets of 40, 20, and 40 tasks.

\paragraph{Scores and labels.}
We tested whether higher scores ranked steps labeled as needing
further reasoning above other steps. The labels reflect whether
the proposed continuation remained appropriate after the observation.
The test set contains 313 non-ambiguous annotation items from
40 tasks. The labels were produced with AI assistance and reviewed
by humans. Individual human judgments are unavailable, and the
effect of leaving the label codes undefined in the original judge
prompt is unknown. We treat the labels as provisional.

The raw residual uses the structured mismatch score from
Eq.~\ref{eq:execution-residual}; the development analysis assigned
zero weight to an additional semantic distance. When several steps
map to the same annotation item, their structured scores are
averaged. The gated residual takes the maximum of the raw score and
a binary gate based on expectation quality and checks on the
action and continuation. The heuristic baseline combines execution
signals with an action check. The learned baseline uses logistic
regression fitted on the development split with observation
embeddings and structured execution features. It uses neither
expectation nor continuation and differs from the classifier used
in the online comparison.

\begin{table}[t]
  \centering
  \begin{tabular}{@{}lrr@{}}
    \toprule
    Score & ROC-AUC & 95\% CI \\
    \midrule
    Expectation gate only & 0.619 & [0.564, 0.684] \\
    Heuristic with action gate & 0.732 & [0.671, 0.792] \\
    \textbf{Raw structured residual} & 0.739 & [0.685, 0.791] \\
    \textbf{Gated residual} & 0.743 & [0.681, 0.811] \\
    Learned observation only & \textbf{0.749} & [0.670, 0.821] \\
    \bottomrule
  \end{tabular}
  \caption{Ranking reviewed reasoning-demand labels on 313 test
  items from 40 tasks. Intervals use 2,000 task-clustered bootstrap
  resamples. Bold labels identify residual scores; the highest
  observed AUC is also bold.}
  \label{tab:offline-auc}
\end{table}

\paragraph{Association with reviewed labels.}
On the test set (Table~\ref{tab:offline-auc}), adding the residual
to the expectation gate increased AUC by 0.124
(paired 95\% CI [0.092, 0.159]). The gated residual was 0.011
above the heuristic (95\% CI [$-0.046$, 0.076]) and 0.006 below
the learned observation-only baseline (95\% CI [$-0.087$, 0.082],
for the difference in AUC). Both intervals include zero. These
comparisons measure how well the scores rank reviewed labels.
The online evaluation instead compares task success and cost
under policies that select the next model during execution.

\begin{figure*}[t]
  \centering
  \includegraphics[width=.9\textwidth]{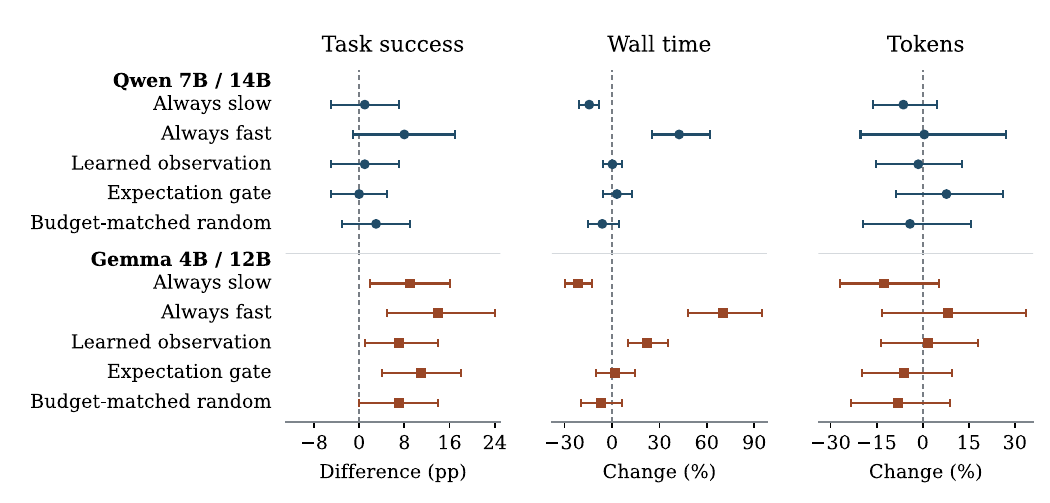}
  \caption{ARFA (residual routing) versus matched baselines on the 100
  reserved tasks for each within-family pair. Success is the
  difference in percentage points; wall time and tokens are percent
  changes from the baseline mean. Positive success differences and
  negative cost changes favor residual routing. Points and bars show
  estimates and paired 95\% task-bootstrap intervals; dashed lines
  mark zero difference.}
  \label{fig:reserved-native}
\end{figure*}

\section{Experimental Setup}
\label{sec:experimental-setup}

\paragraph{Tasks and splits.}
We use 200 InterCode NL2Bash tasks \citep{yang2023intercode}, with
commands executed in an isolated Docker environment. We fix two
disjoint sets of 100 task IDs. The development set consists of
all tasks from the shadow collection. The reserved set is excluded
from router fitting and threshold selection. Earlier standalone runs
profiled eight models on all 200 tasks, including the reserved IDs.
Those runs used a different prompt and agent loop and serve only to
characterize the candidate models.

\paragraph{Online comparisons.}
Table~\ref{tab:online-design} gives the study design. The development
study compares residual, always-fast, and always-slow policies for
four within-family pairs (fast/slow): Qwen2.5-Coder 7B/14B,
Gemma 3 4B/12B, Llama 3.2 3B/Llama 3.1 8B, and
Phi-4 Mini 3.8B/Phi-4 14B. The primary evaluation uses Qwen and
Gemma on the same reserved task IDs under six frozen policies.
The cross-family study uses those same IDs with Qwen 7B/Gemma 12B
and Gemma 4B/Qwen 14B, omitting the expectation-gate-only policy.
A separate development ablation fixes Qwen 7B/Gemma 12B and residual
routing while varying the context passed at model switches.
For a given model pair, routing policies share the same model
artifacts, prompt template, evaluator, and runtime settings.
The reserved matrices use an 8,192-token context, a 900-token
generation cap, a 12-step limit, and temperature zero, with 48
trajectory workers and at most eight concurrent inference requests. The standard history window retains the system message and at most
the four most recent non-system messages, including the current
prompt. All routing policies use the same response schema, which
asks for expectations before execution. The comparison therefore
does not isolate the cost of eliciting expectations from a model
that would not otherwise produce them.

\begin{table}[t]
  \centering
  \begin{tabular}{@{}llrr@{}}
    \toprule
    Study & Split & Cells & Runs \\
    \midrule
    Within-family development & Dev. & $4\times3$ & 1,200 \\
    Primary evaluation & Reserved & $2\times6$ & 1,200 \\
    Cross-family extension & Reserved & $2\times5$ & 1,000 \\
    Handoff ablation & Dev. & $1\times3$ & 300 \\
    \bottomrule
  \end{tabular}
  \caption{Online study design. Each cell evaluates one model pair
  under one policy or handoff mode on 100 tasks.}
  \label{tab:online-design}
\end{table}

\paragraph{Routing controls.}
The two fixed policies use the designated fast or slow model for
all turns. The adaptive policies start with the slow model and
share guards for parsing, exit-status availability, and consecutive
fast calls. The learned observation-only router uses class-balanced
logistic regression on TF--IDF word unigrams and bigrams plus
structured execution features. We fit it on shadow development
labels and select the threshold to maximize balanced accuracy on
the shadow validation labels, preferring the higher threshold on
ties. The selected threshold is approximately $0.6031$.
The expectation-gate-only router uses expectation quality
(Eq.~\ref{eq:expectation-quality}) without comparing expected
and observed outcomes.

On eligible turns, the random router selects the fast model if
a pseudorandom draw is below $\min(1,2b)$. We set the target share
$b$ to $0.377$ for within-family Gemma and $0.40$ for the other
three reserved matrices, using seed $1507$. The observed shares
differed from residual routing by 0.87--1.72 percentage points
across the four matrices, within the five-point matching tolerance.
This procedure matches the share of fast calls approximately;
total call counts and token use can still differ.

\paragraph{Outcomes and analysis.}
A task succeeds if its InterCode reward is at least $0.99$. We
report task success and the mean wall time, token use, and model
calls per attempt, including unsuccessful attempts. We also report
slow-model calls separately. Token use includes prompt and completion
tokens. Wall time covers environment setup, the agent loop, evaluation,
and cleanup. We compare time only within matched matrices and express
cost changes relative to the comparator's mean; negative changes
indicate lower cost. Success differences are in percentage points.
We pair outcomes by task ID and compute 95\% percentile intervals
from 10,000 paired bootstrap resamples. We use exact two-sided
McNemar tests for success comparisons and report unadjusted
$p$-values. Each task--policy condition has one run. The bootstrap intervals
describe variation across tasks, not repeated-run variability.
\section{Results}
\label{sec:results}

\subsection{Residual routing on reserved tasks}

ARFA reduced mean wall time relative to always-slow for both
reserved model pairs, with higher observed success counts
(Table~\ref{tab:reserved-native-absolute}).
Figure~\ref{fig:reserved-native} reports paired differences against
all five baselines.

\begin{table}[t]
  \centering
  \setlength{\tabcolsep}{3.5pt}
  \begin{tabular}{@{}lrrrr@{}}
    \toprule
    Policy & Solved & Time (s) & Tokens & Slow calls \\
    \midrule
    \multicolumn{5}{@{}l}{\textit{Qwen 7B / 14B}} \\
    \textbf{ARFA} & \textbf{42} & 176.1 & 3,029 & 1.78 \\
    Always slow & 41 & 205.8 & 3,233 & 3.03 \\
    Always fast & 34 & \textbf{123.6} & 3,014 & 0.00 \\
    Learned obs. & 41 & 175.7 & 3,074 & 1.73 \\
    Expectation gate & \textbf{42} & 170.8 & \textbf{2,811} & 1.52 \\
    Matched random & 39 & 187.7 & 3,160 & 1.77 \\
    \addlinespace
    \multicolumn{5}{@{}l}{\textit{Gemma 4B / 12B}} \\
    \textbf{ARFA} & \textbf{37} & 323.5 & 3,896 & 1.95 \\
    Always slow & 28 & 411.9 & 4,462 & 3.45 \\
    Always fast & 23 & \textbf{190.0} & \textbf{3,596} & 0.00 \\
    Learned obs. & 30 & 264.5 & 3,830 & 1.87 \\
    Expectation gate & 26 & 318.0 & 4,149 & 1.80 \\
    Matched random & 30 & 348.6 & 4,239 & 2.09 \\
    \bottomrule
  \end{tabular}
  \caption{Outcomes on the 100 reserved tasks for each within-family
  pair. ARFA denotes residual routing. Solved is the task count;
  other columns are means per attempt, including failures.
  Bold numbers identify the highest solved count and lowest mean
  time and token use within each pair, including ties.}
  \label{tab:reserved-native-absolute}
\end{table}

Mean wall time fell by 14.4\% for Qwen (95\% CI: 8.3--20.8\%
lower) and 21.5\% for Gemma (12.6--30.0\% lower), while
slow-model calls fell by 41.3\% and 43.5\%, respectively.
Qwen solved 42 rather than 41 tasks ($+1$ percentage point,
95\% CI [$-5$, $+7$]); Gemma solved 37 rather than 28
($+9$ points, 95\% CI [$+2$, $+16$], McNemar $p=0.0225$).
Mean token use was 6.3\% lower for Qwen and 12.7\% lower for
Gemma, although both intervals included zero. Always-fast had
lower mean time than ARFA but solved fewer tasks: 34 for Qwen
and 23 for Gemma.

The expectation-gate-only control tests the value of comparing
expected and observed outcomes beyond checking expectation
completeness. For Gemma, ARFA solved 37 tasks versus 26 for
the gate ($+11$ points, 95\% CI [$+4$, $+18$], McNemar
$p=0.0074$). For Qwen, both policies solved 42 tasks, and the
gate had lower mean wall time (170.8 versus 176.1\,s) and token use
(2,811 versus 3,029). Thus the Gemma result provides evidence
that the execution comparison can improve on completeness gating,
while the Qwen configuration did not show the same incremental
benefit.

Against learned observation-only routing, Gemma had higher observed
success at a higher mean time. ARFA solved 37 versus 30 tasks
($+7$ points, bootstrap 95\% CI [$+1$, $+14$]; exact McNemar
$p=0.0654$), with 22.3\% higher mean wall time
(95\% CI: 10.0--35.3\% higher) and 1.7\% higher mean token use.
For Qwen, ARFA solved one additional task, used 1.4\% fewer
tokens, and took 0.3\% longer; all three intervals included zero.
Against matched random
routing, both pairs had higher observed success and lower mean
wall time, with the corresponding intervals including zero.

\subsection{Model pairs and full-trajectory cost}

The standalone characterization showed that a smaller model need
not use fewer tokens per task: Qwen 7B averaged 6,429 tokens,
compared with 3,305 for Qwen 14B. These runs used a different
prompt and agent loop from the routing evaluation and characterize
model behavior rather than the effect of routing.

In the matched within-family development runs, ARFA reduced
slow-model calls by 22.6--48.1\% across the four pairs. Observed
mean wall time fell by 4.9\% for Qwen and 30.6\% for Gemma,
but rose by 13.8\% for Llama and 9.8\% for Phi; the intervals
for both increases included zero. For those two pairs, ARFA also
had higher observed success than always-slow (19 versus 16 tasks
for Llama; 33 versus 30 for Phi). Llama used 24.8\% more
tokens than always-slow (95\% CI: 4.7--50.6\% more).

The fast-only runs provide further evidence of additional work:
relative to always-slow, calls per task increased by 26.6\%
for Llama and 37.5\% for Phi. Llama used 23.4\% more tokens
per call and reached the step cap on 12\% rather than 2\%
of tasks. For Phi, repeated actions rose from 0.10 to 0.52
and parse errors from 0.00 to 0.31 per task. These diagnostics
illustrate why slow-call counts alone do not determine total
task cost.

\begin{table}[t]
  \centering
  \setlength{\tabcolsep}{4pt}
  \begin{tabular}{@{}lrrrr@{}}
    \toprule
    Baseline & Success & Time & Tokens & Slow calls \\
    \midrule
    \multicolumn{5}{@{}l}{\textit{Qwen 7B / Gemma 12B}} \\
    Always slow & $+4$ & $-33.5$ & $-25.8$ & $-49.5$ \\
    Always fast & $+5$ & $+211.7$ & $+38.9$ & -- \\
    Learned obs. & $-1$ & $-11.0$ & $-12.8$ & $-11.3$ \\
    Matched random & $+3$ & $-15.4$ & $-17.4$ & $-13.8$ \\
    \addlinespace
    \multicolumn{5}{@{}l}{\textit{Gemma 4B / Qwen 14B}} \\
    Always slow & $-3$ & $-29.8$ & $-7.3$ & $-43.3$ \\
    Always fast & $+14$ & $-27.3$ & $-19.0$ & -- \\
    Learned obs. & $-4$ & $-3.6$ & $+0.1$ & $+4.9$ \\
    Matched random & $-2$ & $-4.3$ & $-8.8$ & $0.0$ \\
    \bottomrule
  \end{tabular}
  \caption{ARFA relative to each baseline on the 100 reserved tasks
  for the cross-family pairs. Entries are ARFA minus baseline:
  success differences are in percentage points, and cost differences
  are percentages of the baseline mean. Positive success differences
  and negative cost changes favor \mbox{ARFA}. A dash denotes an undefined
  percentage change from zero slow calls.}
  \label{tab:mixed-pair-results}
\end{table}

We next evaluated two reserved cross-family pairs to examine whether
the savings persisted with different fast and slow models
(Table~\ref{tab:mixed-pair-results}). With Qwen 7B/Gemma 12B,
ARFA reduced mean wall time by 33.5\% and token use by
25.8\% relative to always-slow, solving 37 rather than 33 tasks
(success difference: $+4$ points, 95\% CI [$-3$, $+11$]).
Against matched random routing, it used 15.4\% less time
(95\% CI: 4.1--25.7\% lower) and 17.4\% fewer tokens
(1.6--31.0\% lower), with a success difference of $+3$ points
(95\% CI [$-3$, $+9$]). Similar fast-call shares therefore
did not imply similar trajectory costs. Against learned
observation-only routing, ARFA solved 37 versus 38 tasks and
used 11.0\% less time (95\% CI: 1.2--19.9\% lower).

With Gemma 4B/Qwen 14B, ARFA reduced mean wall time by 29.8\%
relative to always-slow but solved 39 rather than 42 tasks
($-3$ points, 95\% CI [$-10$, $+4$]). The learned
observation-only policy solved 43 tasks for this pair. Both
cross-family configurations reduced mean time relative to
always-slow, but higher observed success accompanied only the
Qwen 7B/Gemma 12B configuration.

\subsection{Visible state at model switches}

We compared three handoff modes for Qwen 7B/Gemma 12B on 100
development tasks under the same 12-step cap
(Table~\ref{tab:handoff-results}). The model pair and routing
rule were fixed, while the visible context supplied at switches
varied; later trajectories and model selections could consequently
differ. All modes passed visible messages or structured fields
without transferring private reasoning.

\begin{table}[t]
  \centering
  \setlength{\tabcolsep}{3pt}
  \begin{tabular}{@{}lrrrrr@{}}
    \toprule
    Context & Solved & Time (s) & Tokens & Calls & Slow \\
    \midrule
    Bounded history & 29 & 481.7 & 4,642 & 3.56 & 2.29 \\
    \textbf{Structured state} &
    28 & \textbf{379.6} & \textbf{3,644} & 3.67 & 2.43 \\
    Observation only & \textbf{31} & 576.2 & 4,767 & 5.11 & 3.39 \\
    \bottomrule
  \end{tabular}
  \caption{Handoff ablation with Qwen 7B/Gemma 12B on 100
  development tasks. Time, tokens, and calls are means per attempt;
  slow calls are included in total calls. Bold numbers identify the
  highest solved count and lowest mean time and token use.}
  \label{tab:handoff-results}
\end{table}

Structured state had the lowest mean wall time and token use of
the three modes. Relative to bounded visible history, it reduced
time by 21.2\% (95\% CI: 13.2--28.5\% lower) and tokens by
21.5\% (8.4--33.2\% lower). It solved 28 rather than 29 tasks
($-1$ point, 95\% CI [$-6$, $+4$]). Total calls were 3.67
rather than 3.56 per attempt: the lower time and token use occurred
despite a slightly higher call count.

Against observation-only handoff, structured state used 34.1\%
less time and 23.6\% fewer tokens, with 28.2\% fewer total
calls and 28.3\% fewer slow-model calls. It solved 28 rather
than 31 tasks ($-3$ points, 95\% CI [$-8$, $+1$]). The
success intervals do not establish equivalence. Within this
development setting, the cost advantage of structured state shows
why handoff should be evaluated using downstream task success
and resource use as well as the context supplied at a switch.
\section{Discussion}
\label{sec:discussion}

ARFA's gains over always-slow show that execution agreement can
support useful model selection in the tested pairs. The
pre-execution record links this decision to the context available
on the next turn: it supplies both a reference for routing and
explicit state for the receiving model. The model-pair and handoff
results show why these functions need to be assessed over complete
tasks.

\paragraph{Execution agreement and model selection.}
Recording an expectation before execution gives the controller a
reference tied to the proposed action. The Gemma comparison with
the expectation gate shows that using this reference can improve
task success beyond checking whether an expectation was specified
(Table~\ref{tab:reserved-native-absolute}). The Qwen configuration
and comparisons with learned observation-only routing show that
this benefit depends on the models and the comparison policy.
Agreement concerns the recorded prediction: a model following a
mistaken plan can still obtain the outcome it expected.
The residual measures agreement on the checked signals; the
selected model still needs to assess task progress.

The offline and online studies address different questions.
Ranking reviewed continuation judgments
(Table~\ref{tab:offline-auc}) does not identify which model would
handle a turn better. Online routing changes the model's next
decision and the observations available later in the trajectory.
Its value consequently depends on the resulting task success and
cost, which cannot be determined from offline AUC alone.

\paragraph{Model choice and trajectory cost.}
The cost of choosing a model extends beyond the current call.
It includes the later calls, commands, and context processing needed
to complete or terminate the attempt. The Llama and Phi diagnostics
are consistent with additional steps and execution difficulties
offsetting savings on individual calls. They compare whole
policies, however, and do not isolate the contribution of each
failure type. The cross-family results provide a complementary
observation: similar fast-call shares can yield different task
costs and success counts (Table~\ref{tab:mixed-pair-results}).
Selecting a model pair therefore requires measuring the fast
model's behavior over complete attempts, including unsuccessful
ones. Parameter count alone is an insufficient criterion for
assigning the two roles.

\paragraph{Explicit state at a model switch.}
The pre-execution record also supplies context to the receiving
model: the plan and proposed continuation describe the previous
model's stated intent, while the observation records what
happened. In the development handoff ablation, structured state
used less time and fewer tokens than bounded visible history,
despite making slightly more model calls. Observation-only handoff
required the most calls of the three modes
(Table~\ref{tab:handoff-results}). A plausible explanation is that
selected fields retain useful information about the previous
decision while reducing the amount of history processed. The
additional calls under observation-only handoff are consistent
with this explanation; the ablation does not determine which
fields account for the difference.

This finding concerns the organization of visible state. All three
modes operated without transferring private reasoning, so the
experiment leaves the effect of access to that reasoning unmeasured.
Structured state offered the lowest measured time and token use
in this setting, with success counts close to bounded history;
the success interval does not establish equivalence. This supports
structured state as a useful handoff design for the tested setting
and motivates examining what must be retained as tasks become longer.

\paragraph{Questions for longer trajectories.}
A current plan and proposed continuation may omit an earlier
constraint that becomes relevant after several switches.
Longer tasks could test whether retaining or retrieving such
constraints improves recovery and reduces repeated work. Ablating
the plan, expectations, and continuation separately would help
identify which parts of the explicit record support routing and
which support the receiving model. A prompt control without
expectation elicitation would further separate the cost and
behavioral effect of producing this record from the effect of
using it to select models.
\section{Limitations}
\label{sec:limitations}

\paragraph{Evaluation scope.}
All completed task experiments use InterCode NL2Bash, and the
cross-family matrices reuse the reserved task IDs. These IDs were
excluded from router fitting and threshold selection, but appeared
in the earlier standalone characterization. The reserved evaluation
thus tests frozen routing policies within a previously characterized
benchmark. Transfer to repository-level coding, other tool
interfaces, and longer task horizons remains untested.

\paragraph{Routing and prompt design.}
The online controls evaluate the complete residual policy with its
fixed checks and weights; they do not separately estimate the
contribution of each mismatch term or weight. All compared policies
elicit expectations, and measured time and token use include
producing them. The study therefore compares routing strategies
within that shared response schema. The incremental cost and
behavioral effect of elicitation relative to a matched prompt
without these fields remain unmeasured.

\paragraph{Statistical uncertainty.}
Each task--policy condition has one run. The paired bootstrap
intervals describe variation across tasks and do not estimate
repeated-run variability on a fixed task. The McNemar $p$-values
are reported without adjustment for multiple comparisons.

\paragraph{Reasoning-demand annotations.}
The annotations were produced with AI assistance and human review.
Separate reviewer judgments are unavailable for estimating human
agreement across the full set. The original judge prompt left its
label codes undefined, and the impact of this omission was not
measured. These issues qualify the offline associations and the
label-based development of the learned router. Online task success
is measured by the environment evaluator.

\paragraph{Handoff scope.}
The development handoff ablation uses one model pair, a 12-step
cap, and bounded visible history (Table~\ref{tab:handoff-results}).
Structured state reduced cost in this configuration, while its
success intervals do not establish equivalence. Repeated switching
over longer trajectories remains untested. All modes transferred
visible information only, leaving the effect of access to private
reasoning unmeasured.

\paragraph{Serving conditions and cost.}
Latency comparisons are restricted to matched matrices. Differences
in hardware, concurrency, and serving behavior limit transfer of
the absolute timings to other deployments. Token and call counts
characterize inference workload. The GPU records describe the run
environment; policy-level energy consumption was not measured.
\section{Conclusion}
\label{sec:conclusion}

ARFA selects the model for the next reasoning turn by comparing
terminal feedback with expectations recorded before execution.
On the 100 reserved InterCode NL2Bash tasks, the Gemma configuration
solved 37 tasks versus 26 for the expectation gate. This comparison
shows that checking execution agreement can improve routing beyond
checking whether an expectation was sufficiently specified.
Against always-slow, Gemma solved 37 tasks versus 28 and reduced
mean wall-clock time per attempt by 21.5\%. Qwen reduced mean time
by 14.4\%, with 42 tasks solved versus 41. Relative to learned
observation-only routing, Gemma's higher success count came with
longer mean time; Qwen solved one additional task at nearly the
same mean time.

The model-pair experiments show why savings on individual calls
must be assessed over the resulting task trajectory. In the Llama
and Phi development runs, slow-model calls fell while mean task
time rose. The cross-family comparisons also yielded different
success--cost trade-offs across pairs. The behavior of the model
assigned the fast role, including the subsequent calls and commands
it requires, therefore matters alongside its per-call cost.

At a model switch, the pre-execution record serves a further
purpose: it conveys the previous model's stated intent alongside
the actual observation. For the tested development pair,
structured state used less time and fewer tokens than either
bounded history or observation-only handoff. Its success count was
close to bounded history, without establishing equivalent success.
This result concerns the organization of visible information;
none of the modes transferred private reasoning. The ablation
therefore leaves the effect of access to that reasoning unmeasured.

Further experiments should separate the cost and behavioral effect
of eliciting expectations from the effect of using them for routing,
and identify which recorded fields support the receiving model.
Repeated runs on longer coding tasks could test whether the routing
gains persist and whether earlier decisions or constraints must be
retained as model switches accumulate.

\bibliography{references}
\end{document}